\documentclass{jetpl}
\twocolumn

\renewcommand{\Re}{\mathrm{Re }}

\renewcommand{\vec}{\mathbf }

\newcommand{\E}{\mathrm e}

\renewcommand{\D}{\mathrm d}
\newcommand{\I}{\mathrm i}
\newcommand{\pD}{\partial }

\renewcommand{\vec}{\mathbf }

\begin{document}

\newcommand{\red}{\textcolor{red}}

\lat

\title{Merging process for capillary waves in finite systems and energy cascade}

\rtitle{Merging process for capillary waves in finite systems\ldots}

\sodtitle{Merging process for capillary waves in finite systems and energy cascade}

\author{A.\,O.~Korotkevich\/\thanks{e-mail: A.Korotkevich@Skoltech.ru}}

\rauthor{A.\,O.\,Korotkevich}

\sodauthor{Korotkevich}

\address{Center for Engineering Physics, Skolkovo Institute of Science and Technology,\\ Bolshoy Boulevard 30, bld. 1, Moscow 121205, Russia\\~\\
and L.\,D.~Landau Institute for Theoretical Physics, Russian Academy of Sciences,\\
 prosp. Akademika Semenova 1A, Chernogolovka, Moscow region, 142432, Russia}

\dates{12 December 2026}{? December 2026}

\abstract{We consider merging of two capillary waves into one -- one of two leading capillary waves interaction processes, which is responsible for the famous Zakharov-Filonenko direct energy cascade, special case of Kolmogorov-Zakharov wave turbulence cascade, known since middle of 1960s. On a discrete grid of wavenumbers, natural for finite laboratory basins and numerical simulations, resonant three-wave processes of nonlinear interactions --  merging of two waves into one and decay of a wave into pair of waves, are realized only due to nonlinear broadening of the resonant curve. We examine how average steepness $\mu$ of the surface, characteristic nonlinearity measure in the system, influences the realization of these processes for the Kolmogorov-Zakharov cascade. It is shown, that the dynamic range of wavenumbers for inertial interval of the cascade is finite and scales with the steepness as $\sim\mu^{8/3}$.}


\maketitle

\section{Introduction}
The Theory of Wave Turbulence was proposed in the middle of 1960-s, with a cornerstone contribution by V.\,E.~Zakharov~\cite{ZakharovPhD,ZLF1992,Nazarenko2011}. It described statistical approach to description of a nonlinear wave field, governed by so called resonant interactions of waves and resulting in Kolmogorov-Zakharov (KZ) cascades of conserved quantities, manifested by power-like KZ-spectra. One of the classic objects of this theory is nonlinear interaction of capillary waves, which leads to a direct energy cascade, resulting in so called Zakharov-Filonenko~\cite{ZF1967} spectrum, special case of KZ-spectra. Existence of ZF-spectrum was confirmed in both numerical simulations~\cite{PZ1996,PY2014,DFBF2014,PY2015,PY2017} and laboratory experiments~\cite{BKL2002,BKLM2003,ABL2009,ABRL2010,BLMR2015,AAKLLR2015,BFMGF2020}. Recently some new results were obtained for 1D geometry~\cite{KRZF2020,RF2021,KR2025}. Investigation of realization of so called resonant interactions~\cite{ZLF1992,Nazarenko2011} of capillary waves on a homogeneous grid of wavenumbers, standard for finite systems (periodic domain in numerical simulations and limited laboratory basins) has a long history~\cite{Pushkarev1999,DKZ2003cap,KDZ2016}. Indeed, it is well known fact (e.g.~\cite{ZKPD2005}) that conditions for resonant wave interaction of capillary waves:
\begin{equation}
\label{resonant_conditions}
\Omega_{k_1 k_2}^{k_0} = \omega_{k_1} + \omega_{k_2} - \omega_{k_0} = 0,\;\;\;
\vec k_1 + \vec k_2 - \vec k_0 = \vec 0.
\end{equation}
here $\vec k_i$ are wavenumbers of interacting waves, $\omega_k$ is the linear dispersion relation for capillary waves, which depends only on magnitude $k$ of the wavevector, are never fulfilled on a homogeneous grid of wavenumbers exactly. In recent works~\cite{Korotkevich2026LeadingProcess,Korotkevich2026FiniteSystems} in an extensive set of numerical experiments the finite range of scales where the ZF-spectrum is realized was observed. The qualitative explanation of the merging processes for capillary waves on a homogeneous grid of wavenumbers was proposed, but the detailed analysis from the first principles was lacking. In this Letter the analytic theory of the resonant three wave merging interaction on a homogeneous grid is derived from the primordial Hamiltonian dynamical equations and confirmed in a set of numerical simulations. It is shown that qualitative analysis given in~\cite{Korotkevich2026LeadingProcess} is valid, which gives a foundation for explanation of numerical results in~\cite{Korotkevich2026LeadingProcess,Korotkevich2026FiniteSystems} from the point of view of fundamental physical processes in the system.

\section{Basic equations in finite domain}
Standard approach to description of waves on the surface of an ideal fluid is to use potential flow approximation: $\Phi(\vec r, z, t),\vec r = (x,y); \vec v = \vec\nabla\Phi$, which together with incompressibility approximation results in Laplace equation for velocity potential: $(\vec\nabla\cdot \vec v) = \vec\nabla^2 \Phi = 0$. Let us consider also approximation of infinite depth, which is reasonable if characteristic wavelength $\lambda_p \ge h$ is larger than depth of the fluid $h$. Without loss of generality one can choose that in unperturbed state the fluid occupies $XY$-plane $z=0$. Thus, one can say that $\vec r = (x,y)$ is a coordinate vector along the free surface of the fluid and corresponding surface elevation is denoted by $\eta(\vec r, t)$.

It was shown by Zakharov~\cite{Zakharov1968} that such a system is a Hamiltonian one, with corresponding Hamiltonian coordinate $\eta(\vec r, t)$ and as  momentum one needs to use velocity potential on the surface $\psi(\vec r, t)=\Phi(\vec r,z=\eta(\vec r),t)$. The Hamiltonian of the system for purely capillary waves, which is a reasonable approximation for water is characteristic wavelength $\lambda_p \le 5$ mm, is given by the total energy of the system:
\begin{align}
H = \frac{\rho}{2} \iint \D^2 r \int \limits_{-\infty}^{\eta} (\nabla \phi)^2 \D z +\label{Hamiltonian}\\
+\sigma \iint (\sqrt{1 + (\nabla \eta)^2} - 1) \D^2 r,\nonumber
\end{align}
here $\sigma$ is the surface tension coefficient and $\rho$ is the density of the fluid. Unless stated otherwise, we consider finite rectangular domain $L_x\times L_y$ with $x\in[-L_x/2,L_x/2]$ and $y\in[-L_y/2,L_y/2]$ and integrals are evaluated over the whole fluid surface $\iint \D^2 r=\int_{-L_x/2}^{L_x/2}\D x \int_{-L_y/2}^{L_y/2}\D y$. Factoring out $\rho$ and introducing $\sigma'=\sigma/\rho$, one can see, that for Hamiltonian equations:
\begin{equation}
\label{Hamiltonian_equations}
\frac{\partial \eta}{\partial t} = \frac{\delta H}{\delta \psi}, \;\;\;\;
\frac{\partial \psi}{\partial t} = -\frac{\delta H}{\delta \eta},
\end{equation}
one can put $\rho=1$. It is clear that kinetic energy in Hamiltonian is not expressed in terms of $\psi$, but one can use (e.g. see~\cite{ZLF1992}) average steepness or slope of the surface $\mu = \sqrt{\langle|\vec\nabla\eta(\vec r,t)|^2\rangle} \simeq 0.1$ as a small parameter and expand the Hamiltonian~\eqref{Hamiltonian} up to the cubic terms (see detailed derivation for more general case of gravity-capillary waves in Supplemental material of~\cite{Korotkevich2023}):
\begin{align}
H = \frac{1}{2}\iint\left( \sigma' |\nabla \eta|^2 + \psi \hat k  \psi \right) \D^2 r +\label{Hamiltonian_expansion}\\
+\frac{1}{2}\iint\eta\left[ |\nabla \psi|^2 - (\hat k \psi)^2 \right] \D^2 r,\nonumber
\end{align}
here $\hat k = \sqrt{-\vec\nabla^2}$, which will result in the first nonlinear terms in the dynamical equations~\eqref{Hamiltonian_equations}:
\begin{align}
\label{eta_psi_system}
\dot \eta &= \hat k  \psi - (\nabla (\eta \nabla \psi)) - \hat k  [\eta \hat k  \psi],\\
\dot \psi &= \sigma' \vec\nabla^2 \eta - \frac{1}{2}\left[ (\nabla \psi)^2 - (\hat k \psi)^2 \right].\nonumber
\end{align}
Expansion~\eqref{Hamiltonian_expansion} of the Hamiltonian~\eqref{Hamiltonian} is a weakly nonlinear expansion, thus the dynamics of the system~\eqref{eta_psi_system} has to be weakly nonlinear as well. Thus, especially if we have periodic boundary conditions for our domain which is a standard setup for numerical simulation or for analysis of results from experimental basins, it is reasonable to introduce a Fourier series expansion:
\begin{equation}
\label{Fourier_series}
f_{\vec k} = \frac{1}{L_x L_y} \iint f_{\vec r} \E^{-\I {\vec k}\cdot {\vec r}} \D^2 r,\;\;
f_{\vec r} = \sum\limits_{\vec k} f_{\vec k} \E^{\I {\vec k}\cdot {\vec r}},
\end{equation}
here $\sum$ is computed over infinity of all possible values of $\vec k$.

Because $\eta(\vec r)$ and $\psi(\vec r)$ are real valued functions, they obey Hermitian symmetry $f_{\vec k}=f_{-\vec k}^*$, here $^*$ is complex conjugation, thus using only half a complex plain each. It is convenient~\cite{ZLF1992} to introduce normal variables:
\begin{equation}
\label{a_k_substitution}
a_{\vec k} = \sqrt{\frac{\omega_k}{2k}} \eta_{\vec k} + \I \sqrt{\frac{k}{2\omega_k}} \psi_{\vec k},
\end{equation}
here $\omega_k = \sqrt {\sigma' k^3}\sim k^{3/2}$ with $k=|\vec k|$ is the linear dispersion relation for capillary waves. In this variables Hamiltonian equations~\eqref{Hamiltonian_equations} take the form
\begin{equation}
\label{Hamiltonian_eqs_canonical}
\dot a_{\vec k} = -\I \frac{\delta H}{\delta a_{\vec k}^{*}}.
\end{equation}
The second Hamiltonian equation is the complex conjugated one. This is essentially representation of our wave field in terms of elementary excitations $a_{\vec k}$, which are nothing else but solutions of a linearized version of~\eqref{eta_psi_system} or plane waves. It is straightforward to apply Fourier expansion~\eqref{Fourier_series} and substitution~\eqref{a_k_substitution} directly to Hamiltonian equations~\eqref{eta_psi_system}:
\begin{align}
\dot a_{\vec k} &= -\I\omega_k a_{\vec k} -\frac{\I}{2}\sum\limits_{\vec k', \vec k''}M_{\vec k', \vec k''}^{\vec k} a_{\vec k'}a_{\vec k''}\Delta_{\vec k' + \vec k'', \vec k}\nonumber\\
&-\I\sum\limits_{\vec k', \vec k''}M_{\vec k, \vec k''}^{\vec k'} a_{\vec k'}a_{\vec k''}^*\Delta_{\vec k',\vec k + \vec k''}\nonumber\\
&-\frac{\I}{2}\sum\limits_{\vec k', \vec k''}E_{\vec k, \vec k', \vec k''} a_{\vec k'}^* a_{\vec k''}^* \Delta_{-\vec k' - \vec k'', \vec k},\nonumber
\end{align}
here $\Delta_{\vec k, \vec k'}$ is Kronecker delta: $\Delta_{\vec k, \vec k'}=1$ if $\vec k = \vec k'$ and $\Delta_{\vec k, \vec k'}=0$ otherwise. Matrix elements $M_{\vec k', \vec k''}^{\vec k}$ and $E_{\vec k, \vec k', \vec k''}$ are given by following chain of formulae:
\begin{align}
M_{\vec k_1, \vec k_2}^{\vec k_3} &= V_{\vec k_1, \vec k_2}^{k_3} - V_{-\vec k_3, \vec k_2}^{k_1} - V_{-\vec k_3, \vec k_1}^{k_2},\label{matrix_element_M}\\
E_{\vec k_1, \vec k_2}^{\vec k_3} &= V_{\vec k_1, \vec k_2}^{k_3} + V_{\vec k_3, \vec k_2}^{k_1} + V_{\vec k_3, \vec k_1}^{k_2},\label{matrix_element_E}\\
V_{\vec k_1, \vec k_2}^{k_3} &= \sqrt {\frac{\omega_{k_1} \omega_{k_2} k_3}{8 k_1 k_2 \omega_{k_3}}} L_{\vec k_1, \vec k_2},\label{matrix_element_V}\\
L_{\vec k_1, \vec k_2} &= (\vec k_1\cdot \vec k_2) + |k_1||k_2|.\label{matrix_element_L}
\end{align}
It should be noted that $L_{\vec k_1, \vec k_2} \ge 0$, matrix elements $M_{\vec k_1, \vec k_2}^{\vec k_3}$ and $V_{\vec k_1, \vec k_2}^{k_3}$ are symmetric with respect to lower wavevectors exchange $\vec k_1 \leftrightarrow \vec k_2$, while $E_{\vec k_1, \vec k_2}^{\vec k_3}$ is symmetric with respect to all permutations of wavevectors, upper argument notation is introduced for shorter representation only. Because $M_{\vec k', \vec k''}^{\vec k}$ diverge for $\vec k=\vec 0$, we set $\dot a_{\vec 0}=0$.

It should be said that this equation coincides with dynamical equation for $a_{\vec k}$ in the work~\cite{DKZ2003cap} up to constant factors, which originates from different definition of Fourier series, used in that paper:
\begin{equation}
\label{Fourier_integral_series}
f_{\vec k}^{\mathrm{F.i.}} = \frac{1}{2\pi} \iint f_{\vec r} \E^{-\I {\vec k}\cdot {\vec r}} \D^2 r,\;\;
f_{\vec r}^{\mathrm{F.i.}} = \frac{2\pi}{L_x L_y} \sum\limits_{\vec k} f_{\vec k} \E^{\I {\vec k}\cdot {\vec r}},
\end{equation}
which in the limit of infinite domain $L_x, L_y \rightarrow \infty$ corresponds to Fourier integral with symmetric norming -- a standard in works on wave kinetic equations~\cite{ZLF1992}. Comparing~\eqref{Fourier_series} and~\eqref{Fourier_integral_series} one gets: $f_{\vec k}^{\mathrm{F.i.}} = [L_x L_y/(2\pi)]f_{\vec k}$. Using this substitution in the equation above one gets necessary factors.

\begin{figure}
\centering
\includegraphics[width=0.45\textwidth]{"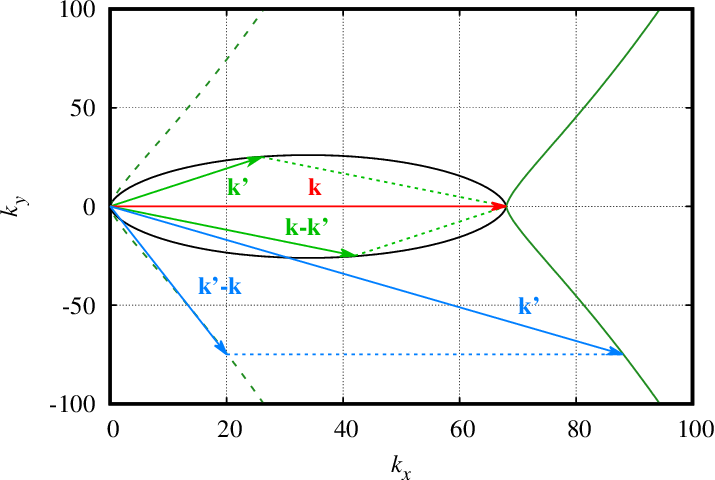"}
\caption{\label{fig:res_manifolds} (Color on-line) Resonant manifolds for $\vec k'$ if $\vec k = (68, 0)$. Black oval shows resonant manifold for the first sum of~\eqref{long_term_slow}, green K-shaped line -- for the second sum. Dashed line is auxiliary, to show position of the second interacting harmonics. Pay attention that the figure has aspect ratio 2:1.}
\end{figure}

For weakly nonlinear system the main dynamics of harmonics $a_{\vec k}$ is rotation of phase with an angular frequency $\omega_k$, which is fast with respect to change of amplitude. Thus it is natural to use the following ansatz $a_{\vec k}(t) = A_{\vec k}(t)\E^{-\I\omega_k t}$, here $A_{\vec k}(t)$ is the slowly changing amplitude, which results in the following equation
\begin{align}
&\dot A_{\vec k} = -\frac{\I}{2}\sum\limits_{\vec k', \vec k''}M_{\vec k', \vec k''}^{\vec k} A_{\vec k'}A_{\vec k''}\E^{-\I\Omega_{\vec k', \vec k''}^{\vec k} t}\Delta_{\vec k' + \vec k'', \vec k}\nonumber\\
&-\I\sum\limits_{\vec k', \vec k''}M_{\vec k, \vec k''}^{\vec k'} A_{\vec k'}A_{\vec k''}^*\E^{\I\Omega_{\vec k, \vec k''}^{\vec k'} t}\Delta_{\vec k',\vec k + \vec k''}\label{slow_dynamics}\\
&-\frac{\I}{2}\sum\limits_{\vec k', \vec k''}E_{\vec k, \vec k'}^{\vec k''} A_{\vec k'}^* A_{\vec k''}^*\E^{\I\Xi_{k',k''}^{k}t} \Delta_{-\vec k' - \vec k'', \vec k},\nonumber
\end{align}
here $\Omega_{\vec k_1, \vec k_2}^{\vec k_3} = \omega_{k_1} + \omega_{k_2} - \omega_{k_3}$ and $\Xi_{k_1,k_2}^{k_3} = \omega_{k_1} + \omega_{k_2} + \omega_{k_3}$. It should be noted, that $\Omega_{k_1, k_2}^{k_3}$ is symmetric with respect to permutations of lower arguments $\vec k_1\leftrightarrow \vec k_2$, while $\Xi_{k_1,k_2}^{k_3}$ is symmetric to any permutations of arguments and upper position of an argument was introduced only for shorter notation. Resolving for Kronecker deltas in~\eqref{slow_dynamics}, one gets equation for dynamics of slow amplitudes:
\begin{align}
\dot A_{\vec k} = &-\frac{\I}{2}\sum\limits_{\vec k'}M_{\vec k', \vec k-\vec k'}^{\vec k} A_{\vec k'}A_{\vec k-\vec k'}\E^{-\I\Omega_{k', |\vec k-\vec k'|}^{k} t}\nonumber\\
&-\I\sum\limits_{\vec k'}M_{\vec k, \vec k'-\vec k}^{\vec k'} A_{\vec k'}A_{\vec k'-\vec k}^*\E^{\I\Omega_{k, |\vec k'-\vec k|}^{k'} t}\label{long_term_slow}\\
&-\frac{\I}{2}\sum\limits_{\vec k'}E_{\vec k, \vec k'}^{-\vec k' -\vec k} A_{\vec k'}^* A_{-\vec k' -\vec k}^*\E^{\I\Xi_{k,k'}^{|\vec k' +\vec k|}t}.\nonumber
\end{align}
It should be noted that $\Xi_{k_1,k_2}^{k_3}>0$ for any non-trivial choice of wavevectors, thus it cannot give resonance even on continuous grid of wavevectors.
In order to understand what processes are described by resonant terms in the right hand side (RHS) of~\eqref{long_term_slow} one can, without loss of generality, set $\vec k$ to some vector (e.g. $\vec k = (68, 0)$), then require $\Omega_{\vec k', \vec k-\vec k'}^{\vec k}=0$ (meaning $\omega_k=\omega_{k'} + \omega_{|\vec k-\vec k'|}$) for one resonant curve and $\Omega_{\vec k, \vec k'-\vec k}^{\vec k'}=0$ (meaning $\omega_{k'}= \omega_k + \omega_{|\vec k'-\vec k|}$) for another. Results are shown in Fig.~\ref{fig:res_manifolds}, where black oval shows resonant manifold for the first sum of~\eqref{long_term_slow} and green K-shaped line -- for the second sum.
As was mentioned before, resonance conditions~\eqref{resonant_conditions} are practically never fulfilled on a homogeneous grid for capillary waves' dispersion relation. Thus, in order to understand under what conditions one can nevertheless realize resonant interactions leading to direct cascade on a grid typical for numerical simulations and laboratory experiments, we first need to consider a simplest case of two merging waves.

\section{Merging of two harmonics}
\begin{figure}
\centering
\includegraphics[width=0.45\textwidth]{"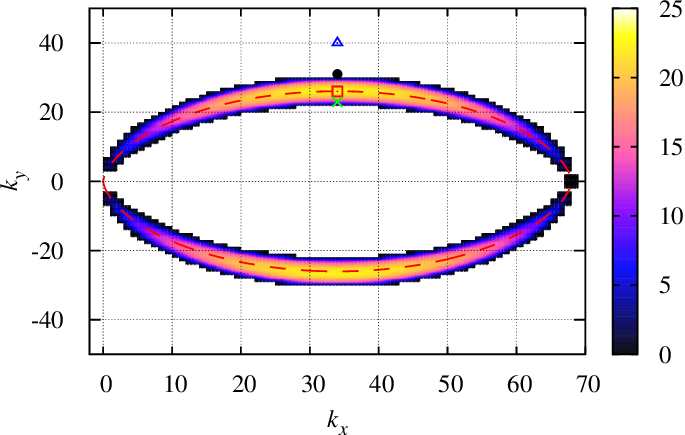"}
\caption{\label{fig:res_increment} (Color on-line) Increment ($\Re(\lambda)$ from~\eqref{increment}) on a plane of $\vec k_1$ if $\vec k_0 = (68, 0)$. Red dashed line shows part of the corresponding resonant curve. Red square shows harmonic with $\vec k_1=(34,26)$, which is the closest to the resonance in the case of $2\pi\times 2\pi$ domain. Green $\times$-shaped cross marks harmonic with $\vec k_1=(34,23)$ which is still in resonance, but on the border of the $\Re(\lambda)>0$ region. Black filled circle shows harmonic with $\vec k_1=(34,31)$ which is slightly off the $\Re(\lambda)>0$ region, while blue triangle mark strongly off the resonance harmonics with $\vec k_1=(34,40)$. The same color coding used in Fig.~\ref{fig:A_k_0_abs_vs_t}}
\end{figure}

Let us choose two waves with wavenumbers $\vec k_1$ and $\vec k_2$ on the black oval of Fig.~\ref{fig:res_manifolds} corresponding to green arrows $\vec k'$ and $\vec k - \vec k'$, so that they will resonantly merge into the third wave $\vec k_0$ (pay attention, that $k_0 \ge k_1, k_2$, thus such process describes excitation of smaller scales by larger ones), corresponding to the red arrow on this figure. Numerical simulations of such a process can be found in~\cite{Korotkevich2026LeadingProcess}. Let us set initial amplitudes of other harmonics, including $a_{\vec k_0}$, to be on a numerical noise level, many orders of magnitude lower than $|a_{\vec k_1}|$ and $|a_{\vec k_2}|$. Resonance conditions~\eqref{resonant_conditions} for this process can be written as:
\begin{equation}
\label{resonant_conditions_012}
\omega_{k_1} + \omega_{k_2} = \omega_{k_0},\;\;\;
\vec k_1 + \vec k_2 = \vec k_0.
\end{equation}
It should be said, that although another resonant branch exists, taking into account that in most of realistic cases Fourier spectrum supposed to be decaying with growth of an absolute wave of $\vec k$, merging of two longer waves (with smaller $\vec k_1$ and $\vec k_2$) into the shorter one $\vec k_0$ looks like stronger process for the transfer of energy from longer to shorter scales, than just a decay of one long wave into two shorter ones (K-shaped resonant curve in Fig.~\ref{fig:res_manifolds}). At least during long time simulations of a decay of monochromatic capillary wave~\cite{KDZ2016} the process~\eqref{resonant_conditions_012} was present at least much stronger, than the alternative one. 
On a homogeneous grid $\Omega_{k_1, k_2}^{k_0}\ne 0$. In such a case, approximation of equation~\eqref{long_term_slow} for dynamics of $A_{\vec k_0}$ up to the first order smallness (every term needs to have at least one harmonic to be either $A_{\vec k_1}$ or $A_{\vec k_2}$ and complex conjugated ones) will be the following:
\begin{align}
&\dot A_{\vec k_0} \simeq -{\I}M_{\vec k_1, \vec k_2}^{\vec k_0} A_{\vec k_1}A_{\vec k_2}\E^{-\I\Omega_{k_1, k_2}^{k_0} t}\nonumber\\
&-\I M_{\vec k_0, -\vec k_2}^{\vec k_1} A_{\vec k_1}A_{-\vec k_2}^*\E^{\I\Omega_{k_0, k_2}^{k_1} t}\nonumber\\
&-\I M_{\vec k_0, -\vec k_1}^{\vec k_2} A_{\vec k_2}A_{-\vec k_1}^*\E^{\I\Omega_{k_0, k_1}^{k_2} t}\nonumber\\
&-\I M_{\vec k_0, \vec k_1}^{\vec k_0+\vec k_1} A_{\vec k_0+\vec k_1}A_{\vec k_1}^*\E^{\I\Omega_{k_0, k_1}^{|\vec k_0+\vec k_1|} t}\label{A_k0_derivative}\\
&-\I M_{\vec k_0, \vec k_2}^{\vec k_0+\vec k_2} A_{\vec k_0+\vec k_2}A_{\vec k_2}^*\E^{\I\Omega_{k_0, k_2}^{|\vec k_0+\vec k_2|} t}\nonumber\\
&-\I E_{\vec k_0, \vec k_1}^{-\vec k_0 -\vec k_1} A_{\vec k_1}^* A_{-\vec k_0 -\vec k_1}^*\E^{\I\Xi_{k_0,k_1}^{|\vec k_0 +\vec k_1|}t}\nonumber\\
&-\I E_{\vec k_0, \vec k_2}^{-\vec k_0 -\vec k_2} A_{\vec k_2}^* A_{-\vec k_0 -\vec k_2}^*\E^{\I\Xi_{k_0,k_2}^{|\vec k_0 +\vec k_2|}t}\nonumber
\end{align}
Although the first term in the RHS is by many orders of magnitude larger, than the next terms, we keep them, because during the derivation of the second derivative of $A_{\vec k_0}$, derivatives of large harmonics $\dot A_{\vec k_1}$ and $\dot A_{\vec k_2}$ at initial stage of evolution will be small, while derivatives of very small harmonics (e.g. $\dot A_{-\vec k_1}$ and $\dot A_{-\vec k_2}$) might be large. At the same time, if one needs to evaluate specifically $\dot A_{\vec k_0}$, only the first term has to be taken into account. Computing derivative of~\eqref{A_k0_derivative} one gets the following bulky expression (this is shortened version, containing only those summands which will produce $A_{\vec k_0}$-proportional terms without the complex exponent, which are called resonant terms and contribute to homogeneous part of ODE; full version is available in Supplemental Material~\ref{SupplementalMaterial}):
\begin{align}
&\ddot A_{\vec k_0} \simeq -\I(-\I\Omega_{k_1, k_2}^{k_0})M_{\vec k_1, \vec k_2}^{\vec k_0} A_{\vec k_1}A_{\vec k_2}\E^{-\I\Omega_{k_1, k_2}^{k_0} t}\nonumber\\
&-{\I}M_{\vec k_1, \vec k_2}^{\vec k_0} \dot A_{\vec k_1}A_{\vec k_2}\E^{-\I\Omega_{k_1, k_2}^{k_0} t}\nonumber\\
&-{\I}M_{\vec k_1, \vec k_2}^{\vec k_0} A_{\vec k_1}\dot A_{\vec k_2}\E^{-\I\Omega_{k_1, k_2}^{k_0} t}-\ldots\nonumber\\
&-\I M_{\vec k_0, -\vec k_2}^{\vec k_1} A_{\vec k_1} \dot A_{-\vec k_2}^*\E^{\I\Omega_{k_0, k_2}^{k_1} t}-\ldots\nonumber\\
&-\I M_{\vec k_0, -\vec k_1}^{\vec k_2} A_{\vec k_2}\dot A_{-\vec k_1}^*\E^{\I\Omega_{k_0, k_1}^{k_2} t}-\ldots\label{A_k0_second_derivative}\\
&-\I M_{\vec k_0, \vec k_1}^{\vec k_0+\vec k_1} \dot A_{\vec k_0+\vec k_1}A_{\vec k_1}^*\E^{\I\Omega_{k_0, k_1}^{|\vec k_0+\vec k_1|} t}-\ldots\nonumber\\
&-\I M_{\vec k_0, \vec k_2}^{\vec k_0+\vec k_2}\dot A_{\vec k_0+\vec k_2}A_{\vec k_2}^*\E^{\I\Omega_{k_0, k_2}^{|\vec k_0+\vec k_2|} t}-\ldots\nonumber\\
&-\I E_{\vec k_0, \vec k_1}^{-\vec k_0 -\vec k_1} A_{\vec k_1}^*\dot A_{-\vec k_0 -\vec k_1}^*\E^{\I\Xi_{k_0,k_1}^{|\vec k_0 +\vec k_1|}t}-\ldots\nonumber\\
&-\I E_{\vec k_0, \vec k_2}^{-\vec k_0 -\vec k_2} A_{\vec k_2}^*\dot A_{-\vec k_0 -\vec k_2}^*\E^{\I\Xi_{k_0,k_2}^{|\vec k_0 +\vec k_2|}t}\nonumber
\end{align}
Now one needs to compute every time derivative using~\eqref{long_term_slow} (available in Supplemental Material~\ref{SupplementalMaterial} as well) and keep only terms which contain at least one of the merging large harmonics $A_{\vec k_1}$ and $A_{\vec k_2}$ or their complex conjugate. There will be many terms with oscillating exponents and without $A_{\vec k_0}$ factor, which can be considered as an external forcing. Here we shall keep only resonant terms with $A_{\vec k_0}$ (homogeneous part of ODE) and not list others explicitly:
\begin{align}
&\ddot A_{\vec k_0} \simeq -\I\Omega_{k_1, k_2}^{k_0}\dot A_{\vec k_0}\nonumber\\
&-\left[(M_{\vec k_1, \vec k_2}^{\vec k_0})^2|A_{\vec k_2}|^2 + (M_{\vec k_1, \vec k_2}^{\vec k_0})^2|A_{\vec k_1}|^2\right] A_{\vec k_0}\nonumber\\
&+\left[(M_{\vec k_0, -\vec k_2}^{\vec k_1})^2|A_{\vec k_1}|^2 + (M_{\vec k_0, -\vec k_1}^{\vec k_2})^2|A_{\vec k_2}|^2\right] A_{\vec k_0}\nonumber\\
&-\left[(M_{\vec k_0, \vec k_1}^{\vec k_0+\vec k_1})^2|A_{\vec k_1}|^2 + (M_{\vec k_0, \vec k_2}^{\vec k_0+\vec k_2})^2|A_{\vec k_2}|^2\right]A_{\vec k_0}\nonumber\\
&+\left[(E_{\vec k_0, \vec k_1}^{-\vec k_0 -\vec k_1})^2|A_{\vec k_1}|^2 + (E_{\vec k_0, \vec k_2}^{-\vec k_0 -\vec k_2})^2|A_{\vec k_2}|^2\right]A_{\vec k_0}\nonumber\\
&+\text{oscillatory forcing}\label{homogeneous_and_forcing}
\end{align}
One can consider it as a second order linear (in reality linearized) ODE for a complex function with external harmonic forcing (we neglect time dependence of $A_{\vec k_1}$ and $A_{\vec k_2}$ at the initial stage of evolution). Standard approach is to solve first homogeneous part:
\begin{align}
&\ddot A_{\vec k_0} +\I\Omega_{k_1, k_2}^{k_0}\dot A_{\vec k_0}\nonumber\\
&-\left\{\left[(E_{\vec k_0, \vec k_1}^{-\vec k_0 -\vec k_1})^2 + (M_{\vec k_0, -\vec k_2}^{\vec k_1})^2 - (M_{\vec k_1, \vec k_2}^{\vec k_0})^2\right.\right.\nonumber\\
&-\left.(M_{\vec k_0, \vec k_1}^{\vec k_0+\vec k_1})^2\right]|A_{\vec k_1}|^2 +\left[(E_{\vec k_0, \vec k_2}^{-\vec k_0 -\vec k_2})^2 + (M_{\vec k_0, -\vec k_1}^{\vec k_2})^2\right.\nonumber\\ 
&\left.\left.- (M_{\vec k_1, \vec k_2}^{\vec k_0})^2 - (M_{\vec k_0, \vec k_2}^{\vec k_0+\vec k_2})^2\right]|A_{\vec k_2}|^2\right\}A_{\vec k_0}=0\label{homogeneous},
\end{align}
then to add particular solution satisfying external forcing. Usual ansatz $A_{\vec k_0}(t)=A_{\vec k_0}(0)\E^{\lambda t}$ results in characteristic equation which has following solutions:
\begin{align}
\lambda_{1,2} &= -\frac{\I}{2}\Omega_{k_1, k_2}^{k_0}\nonumber\\
&\pm \sqrt{\left(M_1|A_{\vec k_1}|^2+M_2|A_{\vec k_2}|^2\right) - \frac{1}{4}\left(\Omega_{k_1, k_2}^{k_0}\right)^2},\label{increment}
\end{align}
where
\begin{align}
M_1 &= (E_{\vec k_0, \vec k_1}^{-\vec k_0 -\vec k_1})^2 + (M_{\vec k_0, -\vec k_2}^{\vec k_1})^2 - (M_{\vec k_1, \vec k_2}^{\vec k_0})^2\nonumber\\
&-(M_{\vec k_0, \vec k_1}^{\vec k_0+\vec k_1})^2,\label{M_1}\\
M_2 &= (E_{\vec k_0, \vec k_2}^{-\vec k_0 -\vec k_2})^2 + (M_{\vec k_0, -\vec k_1}^{\vec k_2})^2 - (M_{\vec k_1, \vec k_2}^{\vec k_0})^2\nonumber\\
&- (M_{\vec k_0, \vec k_2}^{\vec k_0+\vec k_2})^2.\label{M_2}
\end{align}
In order to have positive real part in~\eqref{increment}, we need to have positive values for~\eqref{M_1} and~\eqref{M_2} in significant part of a wavenumbers plane close to the resonant curve (see Fig.~\ref{fig:res_manifolds}), so that negative term under the square root sign (quarter of squared frequency mismatch) is small by magnitude. Let us plot a real part of the increment~\eqref{increment} as a function of $\vec k_1$ for a given wavevector $\vec k_0$ at which we are expecting new wave generation. Specifically, we use the same $\vec k_0=(68,0)$ as in Fig.~\ref{fig:res_manifolds} and consider domain $2\pi\times 2\pi$ (typical for numerical simulations of surface waves, e.g. see~\cite{Onorato2002,DKZ2003grav,DKZ2004,ZKPD2005,ZKPR2007,KPRZ2008,Korotkevich2008PRL,Korotkevich2012MCS,Korotkevich2013JETPL,KZ2015,KPZ2019,Korotkevich2023}), thus all wavevectors' components are integers. We specify average steepness as $\mu=0.1$, then two merging harmonics amplitudes (for simplicity $|A_{\vec k_1}|=|A_{\vec k_2}|$) are given by the following formula (see Appendix at~\cite{Korotkevich2026LeadingProcess}):
\begin{equation}
|A_{\vec k_1}|^2=|A_{\vec k_2}|^2=\frac{\mu^2}{\frac{k_1^3}{\omega_{k_1}}+\frac{k_2^3}{\omega_{k_2}}}.
\end{equation}
Surface $\Re(\lambda)>0$ as a function of $\vec k_1$ for specific $\vec k_0$, where $\lambda$ is given by~\eqref{increment}, is shown in Fig.~\ref{fig:res_increment}. We should remind that $\vec k_2 = \vec k_0 - \vec k_1$.
One can see that situation is in a way similar to the decay of the monochromatic capillary wave, which was considered in details in~\cite{DKZ2003cap,KDZ2016} and confirms qualitative explanation of the process given in~\cite{Korotkevich2026LeadingProcess}. Specifically, one can see that the location of the strongest growth of harmonics during a decay of a monochromatic capillary wave corresponds to the best harmonics to merge into the same wave.

\begin{figure}
\centering
\includegraphics[width=0.45\textwidth]{"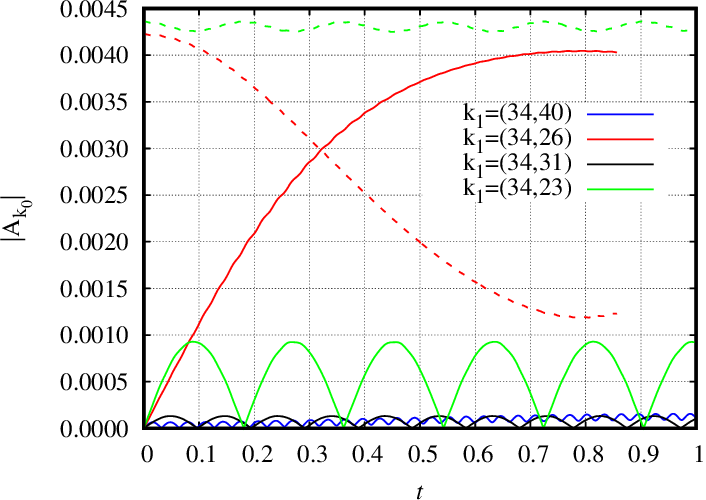"}
\caption{\label{fig:A_k_0_abs_vs_t} (Color on-line) Dynamics of $|A_{\vec k_0}(t)|$ for several choices of $\vec k_1$. The same color coding used for harmonics marks in Fig.~\ref{fig:res_increment}. The most resonant harmonic $k_1=(34,26)$ demonstrates the strongest growth. Harmonics with $k_1=(34,23)$ on the border of the region $\Re(\lambda)>0$ shows weaker growth. Harmonics which are strongly off the resonance demonstrate no significant growth, only beatings. Dashed lines of the same color show dynamics of $|A_{\vec k_1}|(t)$.}
\end{figure}

Now let us consider dynamics of the $A_{\vec k_0}$ for different $\vec k_1$ shown as separate marks in Fig.~\ref{fig:res_increment}. General solution of~\eqref{homogeneous_and_forcing} is a linear combination $A_{\vec k_0}(t) = C_1\E^{\lambda_1 t} + C_2\E^{\lambda_2 t} + F_p \E^{\I\omega_f t}$, where $F_p \E^{\I\omega_f t}$ is a particular solution satisfying forcing term in the RHS of~\eqref{homogeneous_and_forcing} with frequency $\omega_f$. Because~\eqref{homogeneous_and_forcing} is an undamped (complex) harmonic oscillator equation, influence of solution of homogeneous part may be significant. Indeed, let us suppose that $\Re(\lambda)>0$ in~\eqref{increment}. Then for $|A_{\vec k_0}(t)|^2$ one gets (omitting exponentially decaying term):
\begin{equation}
\label{A_k0_sqr}
|A_{\vec k_0}(t)|^2 = |C|^2\E^{t\Re(\lambda)} + |F_p|^2 + 2\Re[CF^*\E^{(\lambda-\I\Omega)t}].
\end{equation}
The last term has exponentially growing amplitude multiplied by sinusoidal function. It should be noted, that $F_p$ can be a large value, as some of the forcing terms in RHS of~\eqref{homogeneous_and_forcing} have large factors. For example, in the full version of~\eqref{A_k0_second_derivative} (available in Supplemental Material~\ref{SupplementalMaterial}) there are terms with $\Xi_{k_0,k_1}^{|\vec k_0 +\vec k_1|}$-like factors, which even for the most resonant choice $\vec k_1=(34,26)$ for $\vec k_0=(68,00)$ on an integer grid of wavevectors components (domain $2\pi\times 2\pi$) are $\Xi_{k_0,k_1}^{|\vec k_0 +\vec k_1|}\approx 1900$. Also, as it is known from the theory of linear oscillator, $F_p$ has a denominator with difference of squared forcing frequency and squared real and imaginary parts of $\lambda$, which can be small. Thus, for small initial amplitude $|C|$ the last term in~\eqref{A_k0_sqr} is the most interesting one. Let us have a look at simulations of the system~\eqref{eta_psi_system} in a periodic domain $2\pi\times 2\pi$ (algorithm is described in~\cite{KDZ2016}, accuracy of Hamiltonian conservation for iterations was $10^{-14}$). Let us suppose we have two merging waves $A_{\vec k_1}$ and $A_{\vec k_2}$ which are merging (or not, depending on mismatch in resonance conditions~\eqref{resonant_conditions_012}) into $\vec k_0 = \vec k_1 + \vec k_2$. For simplicity let us consider two waves of the same initial amplitude, corresponding to $\mu=0.1$, located in the vicinity of the maximum of increment (see harmonics marks in Fig.~\ref{fig:res_increment}) symmetrically with respect to $\vec k_0=(68,0)$. The dynamics of $|A_{\vec k_0}(t)|$ for several choices of $\vec k_1$ is shown in Fig.~\ref{fig:A_k_0_abs_vs_t} (color coding for lines is the same as for harmonics marks in Fig.~\ref{fig:res_increment}).
One can observe the picture which is expected: the more resonant harmonics (small $|\Omega_{\vec k_1,\vec k_2}^{\vec k_0}|$ which guarantees $|\Re(\lambda)|>0$) demonstrate strong growth, while off the resonance harmonics demonstrate only small amplitude beatings. This is in good agreement with simulations in~\cite{PY2017}, where phase synchronism was demonstrated only close to resonant curves (see Fig.~\ref{fig:res_manifolds}). Significantly off the resonance harmonics demonstrate only beatings without noticeable growth. It should be emphasized, that all previous theory was built for the initial stage of harmonics evolution only under assumption $|A_{\vec k_0}|\ll |A_{\vec k_1}|,|A_{\vec k_2}|$, thus when merging harmonics and the resulting one become comparable, our theory is not longer applicable. For example, for the case of $k_1=(34,23)$ the merging harmonics are located a the very edge of $|\Re(\lambda)|>0$ region (see Fig.~\ref{fig:res_increment}), thus when they loose energy, transferring it to $A_{\vec k_0}$, condition $|\Re(\lambda)|>0$ is no longer valid. Indeed, in the linear approximation total energy of three interacting harmonics is $\omega_{k_0} |A_{\vec k_0}|^2 + \omega_{k_1} |A_{\vec k_1}|^2 + \omega_{k_2} |A_{\vec k_2}|^2\approx \text{const}$, which results in deeps in dashed lines $|A_{\vec k_1}|$ in Fig.~\ref{fig:A_k_0_abs_vs_t} at maxima of $|A_{\vec k_0}|$. When after some growth of $A_{\vec k_0}$ resonant merging stops, decay of the $A_{\vec k_0}$ can start as in~\cite{DKZ2003cap}.

\section{Merging of waves on a ZF-spectrum.}
\begin{figure}
\centering
\includegraphics[width=0.45\textwidth]{"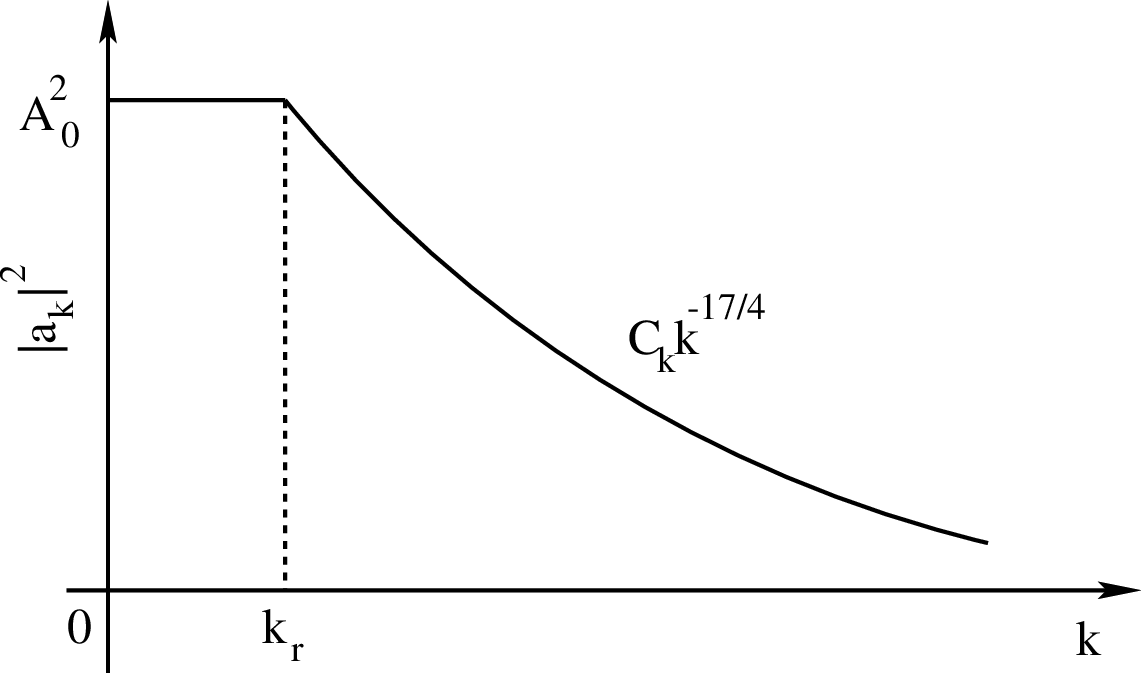"}
\caption{\label{fig:spectrum_model} Model of the spectrum $|a_{k}|^2$. Constant spectrum $A_0^2$ in the interval $k\in[0,k_r]$ which continuously changes into the ZF-spectrum $|a_{k}|^2=C_k k^{-17/4}$ for smaller scales $k\in[k_r,+\infty)$.}
\end{figure}

\begin{figure}
\centering
\includegraphics[width=0.45\textwidth]{"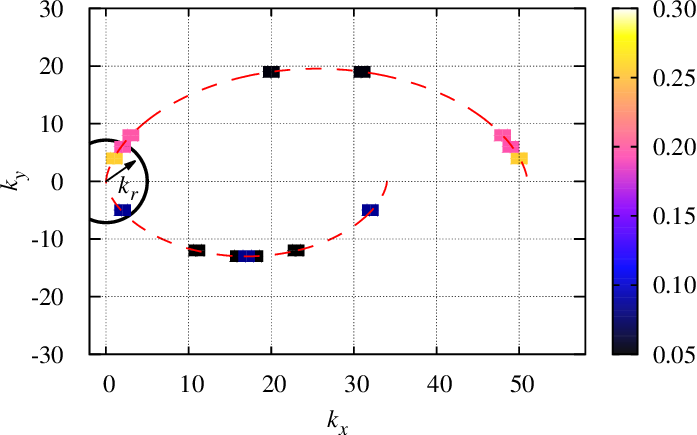"}
\caption{\label{fig:increments_comparison} Comparison of merging increments $\Re(\lambda)$ as a function of $\vec k_1$ for $\vec k_0=(51,0)$ (upper half) and $\vec k_0=(34,0)$ (lower half) for a model ZF-spectrum shown in Fig.~\ref{fig:spectrum_model} corresponding to $\mu=0.2$ with $k_r=5$. Because increments are symmetric with respect to $k_y=0$ line, only half of the curve is shown. Dashed lines show halves of the resonant curves.}
\end{figure}

Let us consider merging of two waves for the established Zakharov-Filonenko spectrum. The simple but realistic model of isotropic (no dependence on azimuthal angle) spectrum is presented in Fig.~\ref{fig:spectrum_model}.
As it was shown in~\cite{Korotkevich2026LeadingProcess} for this model spectrum $\mu^2\simeq(L_x L_y/2\pi)(A_0^2/\sqrt{\sigma'})(34/21)k_r^{7/2}$,
which allows us to determine the only free parameter of the model $A_0$ using average steepness of the surface $\mu$. Thus we can plot increment~\eqref{increment} for $A_{\vec k_0}$ using for $|A_{\vec k_1}|^2$ and $|A_{\vec k_2}|^2$ values from this model spectrum. In a recent work~\cite{Korotkevich2026LeadingProcess} ZF-spectrum for initial $\mu=0.2$ and $k_r=5$ were obtained as a result of simulation of decaying turbulence. It was shown, that the range of realization of the $n_k\sim k^{-17/4}$ spectrum is finite and shrinks with decrease of average steepness. From qualitative consideration it was shown that decrease of this range might be explained influence of nonlinear broadening weakening as average steepness goes down. Now we have explicit quantitative description of the merging process and can apply this new knowledge to the problem. The results of plotting $\Re(\lambda)$ according to~\eqref{increment} for two cases of $\vec k_0$ are shown in Fig.~\ref{fig:increments_comparison}.
The largest dynamic range for ZF-spectrum in~\cite{Korotkevich2026LeadingProcess} was less than a decade, this is why one of the choice is $\vec k_0=(51,0)$. At the same time, even for smaller steepness $\mu=0.15$ the range was a little bit more than half a decade. This is the reason for the second choice $\vec k_0=(34,0)$. Let us recall that ZF-spectrum of direct cascade is derived under an assumption of local interaction in wavenumbers space (similar scales interact). One can see in Fig.~\ref{fig:increments_comparison} that this is true for $\vec k_0=(34,0)$ and completely wrong for $\vec k_0=(51,0)$ where nonlocal interactions play the main role. If we recall Fig.~\ref{fig:res_increment} one can see that the maximum of merging happens with $\vec k_1$ in the vicinity of the middle of the resonant curve, thus (from resonant condition on frequencies) $k_1\simeq 2^{-2/3} k_0$, so it is really interaction of similar scales. On a fast decaying ZF-spectrum the further we go in higher wavenumbers from $k_r$, the more nonlocal interactions become. Let us understand it from~\eqref{increment} following the qualitative consideration given in~\cite{Korotkevich2026LeadingProcess}. The key for working energy transfer mechanism is the positiveness of expression under square root sign. All matrix elements are homogeneous functions, because they are linear combinations of~\eqref{matrix_element_V} for which the following is true $V_{\varepsilon\vec k_1, \varepsilon\vec k_2}^{\varepsilon k_3}=\varepsilon^{9/4} V_{\vec k_1, \vec k_2}^{k_3}$. So squared matrix elements $M_{1,2}(\varepsilon \vec k_{0,1,2})\sim \varepsilon^{9/2} M_{1,2}(\vec k_{0,1,2})$. Expressing $n_k=C_k k^{-17/4}$ through $\mu$ gives $|a_k|^2 \approx [L_x L_y\sqrt{\sigma'}/(2\pi)](21/34)k_r^{3/4}\mu^2 k^{-17/4}$, thus $|a_{\varepsilon k}|^2 = \varepsilon^{-17/4}|a_{k}|^2$. As a result positive part under square root in~\eqref{increment} scales as $\varepsilon^{9/2}\varepsilon^{-17/4}=\varepsilon^{1/4}$. The change of $\Omega_{k_1, k_2}^{k_0}$ can be estimated as $\Delta\Omega_{k_1, k_2}^{k_0}\approx (\pD \Omega_{k_1, k_2}^{k_0}/\pD k)\Delta k$, where $\Delta k \simeq 2\pi/L$, here $L$ is the characteristic size of the domain. Thus $\Delta \Omega_{\varepsilon k_1, \varepsilon k_2}^{\varepsilon k_0} \approx \varepsilon^{1/2} \Delta \Omega_{k_1 k_2}^{k_0}$ meaning that the negative squared mismatch term scales as $\varepsilon$, which is faster, than the nonlinear term. In other words, ZF-spectrum decays to fast, so the further we go in higher $k$'s the worse situation becomes for resonant interaction. This is exactly shown in Fig.~\ref{fig:increments_comparison}, where for $\vec k_0=(51,0)$ we have practically only nonlocal interaction with the spectral peak, while for $\vec k_0=(34,0)$ we have interaction of similar scales along the resonant curve. Equating both terms under square root sign in~\eqref{increment} we can find critical scale $k_c=\varepsilon k_r$ where they become approximately equal. This simple computation~\cite{Korotkevich2026LeadingProcess} gives the scaling:
\begin{equation}
k_c \sim \mu^{8/3} k_r,
\end{equation}
which was recently confirmed by numerical simulations in~\cite{Korotkevich2026FiniteSystems}. Due to fast decaying ZF-spectrum amplitudes of merging waves are much larger than the initial amplitude of resulting wave, thus linearized equations~\eqref{A_k0_second_derivative} still give reasonable approximation. The influence of many pairs of waves merging into the resulting waves was considered qualitatively in~\cite{Korotkevich2026LeadingProcess}, the more detailed analysis of it, similar to one represented in this paper, will be done separately.

\section{Conclusion and Discussion.}
We considered quasi-resonant three waves merging process for capillary waves on the homogeneous grid of wavevectors, standard finite systems, e.g. for numerical simulations and experiments in laboratory basins. Starting from primordial Hamiltonian equations for normal variables, linearized equations were derived and analyzed. It was shown that this is a threshold process, if the amplitude of merging waves is lower than some critical value the growth rate has zero real part and only forced beatings are observed which do not give energy flux in wavenumbers space, while for satisfied quasi-resonant conditions ($\Re(\lambda)>0$ in~\eqref{increment}) fast growth of result of the merging of waves is observed. This is another confirmation that the base process for the formation of the direct energy cascade in accordance with the Wave Turbulence Theory, proposed by V.\,E.~Zakharov~\cite{ZakharovPhD,ZLF1992,Nazarenko2011} in the middle of 1960-s, is realizable in finite systems. At the same time, from the obtained quantitative results it follows, that the special case of Kolmogorov-Zakharov spectra, ZF-spectrum~\cite{ZakharovPhD,ZF1967} has a finite dynamic range of scales where locality hypothesis (interaction of similar scales as a leading process) is valid. This result gives quantitative theoretical explanation from the first principles to numerical observations in recent works~\cite{Korotkevich2026LeadingProcess,Korotkevich2026FiniteSystems}. Because ZF-spectrum decays fast, the linearized equations, derived under assumption of strongly different amplitudes, give reasonable approximation even for the case of spectrum distribution. Next problems which will be addressed outside of this Letter are related to the more detailed analysis of influence of number of pairs of waves which merge into the one wave, which following qualitative consideration in~\cite{Korotkevich2026LeadingProcess} can give scaling of the dynamic range of realization of the ZF-spectrum with the characteristic size of the domain.

\section{Acknowledgements.}
We acknowledge the computing time provided to us by computer facilities
at Landau Institute and the computational resources of the Laboratory of Computational Engineering at the Skolkovo Institute of Science and Technology.
Authors would like to thank the Russian Science Foundation for funding this research in the framework of the grant 25-72-31023. Also authors would like to thank developers of FFTW~\cite{FFTW}, GNU Scientific Library~\cite{GSL}, and the whole GNU project~\cite{GNU} for developing, and supporting this useful and free software.

\section{Funding.}
This work was supported by grant 25-72-31023 of the Russian Science Foundation.

\section{Conflict of Interest.}
The authors of this work declare that they have no conflicts of interest.

\bibliographystyle{jetpl}
\bibliography{surfacewaves}

\onecolumn

\newcommand{\redm}{\mathcolor{red}}
\section{Supplemental Material\label{SupplementalMaterial}}

Equation for slow dynamics of an amplitude for a wavevector $\vec k$:
\begin{align}
\dot A_{\vec k} = &-\frac{\I}{2}\sum\limits_{\vec k'}M_{\vec k', \vec k-\vec k'}^{\vec k} A_{\vec k'}A_{\vec k-\vec k'}\E^{-\I\Omega_{k', |\vec k-\vec k'|}^{k} t}-\I\sum\limits_{\vec k'}M_{\vec k, \vec k'-\vec k}^{\vec k'} A_{\vec k'}A_{\vec k'-\vec k}^*\E^{\I\Omega_{k, |\vec k'-\vec k|}^{k'} t}\label{long_term_slow_SM}\\
&-\frac{\I}{2}\sum\limits_{\vec k'}E_{\vec k, \vec k'}^{-\vec k' -\vec k} A_{\vec k'}^* A_{-\vec k' -\vec k}^*\E^{\I\Xi_{k,k'}^{|\vec k' +\vec k|}t}.\nonumber
\end{align}
Approximation of equation~\eqref{long_term_slow_SM} for dynamics of $A_{\vec k_0}$ up to the first order smallness (every term needs to have at least one harmonic to be either $A_{\vec k_1}$ or $A_{\vec k_2}$ or complex conjugated ones) will be the following:
\begin{align}
&\dot A_{\vec k_0} \simeq -{\I}M_{\vec k_1, \vec k_2}^{\vec k_0} A_{\vec k_1}A_{\vec k_2}\E^{-\I\Omega_{k_1, k_2}^{k_0} t}-\I M_{\vec k_0, -\vec k_2}^{\vec k_1} A_{\vec k_1}A_{-\vec k_2}^*\E^{\I\Omega_{k_0, k_2}^{k_1} t}-\I M_{\vec k_0, -\vec k_1}^{\vec k_2} A_{\vec k_2}A_{-\vec k_1}^*\E^{\I\Omega_{k_0, k_1}^{k_2} t}\nonumber\\
&-\I M_{\vec k_0, \vec k_1}^{\vec k_0+\vec k_1} A_{\vec k_0+\vec k_1}A_{\vec k_1}^*\E^{\I\Omega_{k_0, k_1}^{|\vec k_0+\vec k_1|} t}-\I M_{\vec k_0, \vec k_2}^{\vec k_0+\vec k_2} A_{\vec k_0+\vec k_2}A_{\vec k_2}^*\E^{\I\Omega_{k_0, k_2}^{|\vec k_0+\vec k_2|} t}\label{A_k0_derivative_SM}\\
&-\I E_{\vec k_0, \vec k_1}^{-\vec k_0 -\vec k_1} A_{\vec k_1}^* A_{-\vec k_0 -\vec k_1}^*\E^{\I\Xi_{k_0,k_1}^{|\vec k_0 +\vec k_1|}t}-\I E_{\vec k_0, \vec k_2}^{-\vec k_0 -\vec k_2} A_{\vec k_2}^* A_{-\vec k_0 -\vec k_2}^*\E^{\I\Xi_{k_0,k_2}^{|\vec k_0 +\vec k_2|}t}\nonumber
\end{align}
Although the first term in the RHS is by many orders of magnitude larger, than the next terms, we keep them, because during the derivation of the second derivative of $A_{\vec k_0}$, derivatives of large harmonics $\dot A_{\vec k_1}$ and $\dot A_{\vec k_2}$ at initial stage of evolution will be small, while derivatives of very small harmonics (e.g. $\dot A_{-\vec k_1}$ and $\dot A_{-\vec k_2}$) might be large. At the same time, if one needs to evaluate specifically $\dot A_{\vec k_0}$, only the first term has to be taken into account. Computing derivative of~\eqref{A_k0_derivative_SM} one gets the following bulky expression:
\begin{align}
&\ddot A_{\vec k_0} \simeq -\I\Omega_{k_1, k_2}^{k_0}(-\I M_{\vec k_1, \vec k_2}^{\vec k_0} A_{\vec k_1}A_{\vec k_2}\E^{-\I\Omega_{k_1, k_2}^{k_0} t})-{\I}M_{\vec k_1, \vec k_2}^{\vec k_0} \dot A_{\vec k_1}A_{\vec k_2}\E^{-\I\Omega_{k_1, k_2}^{k_0} t}-{\I}M_{\vec k_1, \vec k_2}^{\vec k_0} A_{\vec k_1}\dot A_{\vec k_2}\E^{-\I\Omega_{k_1, k_2}^{k_0} t}\nonumber\\
&-\I(\I\Omega_{k_0, k_2}^{k_1}) M_{\vec k_0, -\vec k_2}^{\vec k_1} A_{\vec k_1}A_{-\vec k_2}^*\E^{\I\Omega_{k_0, k_2}^{k_1} t}-\I M_{\vec k_0, -\vec k_2}^{\vec k_1} \dot A_{\vec k_1}A_{-\vec k_2}^*\E^{\I\Omega_{k_0, k_2}^{k_1} t}-\I M_{\vec k_0, -\vec k_2}^{\vec k_1} A_{\vec k_1} \dot A_{-\vec k_2}^*\E^{\I\Omega_{k_0, k_2}^{k_1} t}\nonumber\\
&-\I(\I\Omega_{k_0, k_1}^{k_2}) M_{\vec k_0, -\vec k_1}^{\vec k_2} A_{\vec k_2}A_{-\vec k_1}^*\E^{\I\Omega_{k_0, k_1}^{k_2} t}-\I M_{\vec k_0, -\vec k_1}^{\vec k_2} \dot A_{\vec k_2}A_{-\vec k_1}^*\E^{\I\Omega_{k_0, k_1}^{k_2} t}-\I M_{\vec k_0, -\vec k_1}^{\vec k_2} A_{\vec k_2}\dot A_{-\vec k_1}^*\E^{\I\Omega_{k_0, k_1}^{k_2} t}\nonumber\\
&-\I(\I\Omega_{k_0, k_1}^{|\vec k_0+\vec k_1|}) M_{\vec k_0, \vec k_1}^{\vec k_0+\vec k_1} A_{\vec k_0+\vec k_1}A_{\vec k_1}^*\E^{\I\Omega_{k_0, k_1}^{|\vec k_0+\vec k_1|} t}-\I M_{\vec k_0, \vec k_1}^{\vec k_0+\vec k_1} \dot A_{\vec k_0+\vec k_1}A_{\vec k_1}^*\E^{\I\Omega_{k_0, k_1}^{|\vec k_0+\vec k_1|} t}-\I M_{\vec k_0, \vec k_1}^{\vec k_0+\vec k_1} A_{\vec k_0+\vec k_1}\dot A_{\vec k_1}^*\E^{\I\Omega_{k_0, k_1}^{|\vec k_0+\vec k_1|} t}\label{A_k0_second_derivative_SM}\\
&-\I(\I\Omega_{k_0, k_2}^{|\vec k_0+\vec k_2|})M_{\vec k_0, \vec k_2}^{\vec k_0+\vec k_2} A_{\vec k_0+\vec k_2}A_{\vec k_2}^*\E^{\I\Omega_{k_0, k_2}^{|\vec k_0+\vec k_2|} t}-\I M_{\vec k_0, \vec k_2}^{\vec k_0+\vec k_2}\dot A_{\vec k_0+\vec k_2}A_{\vec k_2}^*\E^{\I\Omega_{k_0, k_2}^{|\vec k_0+\vec k_2|} t}-\I M_{\vec k_0, \vec k_2}^{\vec k_0+\vec k_2} A_{\vec k_0+\vec k_2}\dot A_{\vec k_2}^*\E^{\I\Omega_{k_0, k_2}^{|\vec k_0+\vec k_2|} t}\nonumber\\
&-\I (\I\Xi_{k_0,k_1}^{|\vec k_0 +\vec k_1|}) E_{\vec k_0, \vec k_1}^{-\vec k_0 -\vec k_1} A_{\vec k_1}^* A_{-\vec k_0 -\vec k_1}^*\E^{\I\Xi_{k_0,k_1}^{|\vec k_0 +\vec k_1|}t}-\I E_{\vec k_0, \vec k_1}^{-\vec k_0 -\vec k_1}\dot A_{\vec k_1}^* A_{-\vec k_0 -\vec k_1}^*\E^{\I\Xi_{k_0,k_1}^{|\vec k_0 +\vec k_1|}t}-\I E_{\vec k_0, \vec k_1}^{-\vec k_0 -\vec k_1} A_{\vec k_1}^*\dot A_{-\vec k_0 -\vec k_1}^*\E^{\I\Xi_{k_0,k_1}^{|\vec k_0 +\vec k_1|}t}\nonumber\\
&-\I(\I\Xi_{k_0,k_2}^{|\vec k_0 +\vec k_2|})E_{\vec k_0, \vec k_2}^{-\vec k_0 -\vec k_2} A_{\vec k_2}^* A_{-\vec k_0 -\vec k_2}^*\E^{\I\Xi_{k_0,k_2}^{|\vec k_0 +\vec k_2|}t}-\I E_{\vec k_0, \vec k_2}^{-\vec k_0 -\vec k_2}\dot A_{\vec k_2}^* A_{-\vec k_0 -\vec k_2}^*\E^{\I\Xi_{k_0,k_2}^{|\vec k_0 +\vec k_2|}t}-\I E_{\vec k_0, \vec k_2}^{-\vec k_0 -\vec k_2} A_{\vec k_2}^*\dot A_{-\vec k_0 -\vec k_2}^*\E^{\I\Xi_{k_0,k_2}^{|\vec k_0 +\vec k_2|}t}\nonumber
\end{align}
The expression in the round brackets in the first term is nothing else but approximation of $\dot A_{\vec k_0}$ up to the leading terms. Now one needs to compute approximations of all time derivatives using~\eqref{long_term_slow_SM} using the same approach as before (at least one large amplitude in every remaining term). The most interesting terms will be the ones containing $A_{\vec k_0}$ (will be highlighted by red color), which after substitution in~\eqref{A_k0_second_derivative_SM} will cancel oscillating complex exponent in one of the terms. Such terms are called resonant terms. Also, let us remember that $A_{\vec k=\vec 0}=0$, thus such terms are represented as $0$. Let us list all necessary first derivatives (resonant condition $\vec k_0=\vec k_1 + \vec k_2$ will be useful):
\begin{align}
&\dot A_{\vec k_1} \simeq 0-\I M_{\vec k_2,\vec k_1 -\vec k_2}^{\vec k_1} A_{\vec k_2}A_{\vec k_1-\vec k_2}\E^{-\I\Omega_{k_2,|\vec k_1 -\vec k_2|}^{k_1} t}-0-\I M_{\vec k_1, \vec k_2-\vec k_1}^{\vec k_2} A_{\vec k_2}A_{\vec k_2-\vec k_1}^*\E^{\I\Omega_{k_1, |\vec k_2-\vec k_1|}^{k_2} t}\label{A_k1_derivative}\\
&-\I M_{\vec k_1, \vec k_1}^{2\vec k_1} A_{2\vec k_1}A_{\vec k_1}^*\E^{\I\Omega_{k_1, k_1}^{2 k_1} t}\redm{-\I M_{\vec k_1, \vec k_2}^{\vec k_0} A_{\vec k_0}A_{\vec k_2}^*\E^{\I\Omega_{k_1, k_2}^{k_0} t}}
-\I E_{\vec k_1, \vec k_1}^{-2\vec k_1} A_{\vec k_1}^* A_{-2\vec k_1}^*\E^{\I\Xi_{k_1, k_1}^{2 k_1}t}-\I E_{\vec k_1, \vec k_2}^{-\vec k_0} A_{\vec k_2}^* A_{-\vec k_0}^*\E^{\I\Xi_{k_1, k_2}^{k_0}t},\nonumber
\end{align}
\begin{align}
&\dot A_{\vec k_2} \simeq 0-\I M_{\vec k_1,\vec k_2 -\vec k_1}^{\vec k_2} A_{\vec k_1}A_{\vec k_2-\vec k_1}\E^{-\I\Omega_{k_1,|\vec k_2 -\vec k_1|}^{k_2} t}-0-\I M_{\vec k_2, \vec k_1-\vec k_2}^{\vec k_1} A_{\vec k_1}A_{\vec k_1-\vec k_2}^*\E^{\I\Omega_{k_2, |\vec k_1-\vec k_2|}^{k_1} t}\label{A_k2_derivative}\\
&-\I M_{\vec k_2, \vec k_1}^{2\vec k_2} A_{2\vec k_2}A_{\vec k_2}^*\E^{\I\Omega_{k_2, k_2}^{2 k_2} t}\redm{-\I M_{\vec k_2, \vec k_1}^{\vec k_0} A_{\vec k_0}A_{\vec k_1}^*\E^{\I\Omega_{k_2, k_1}^{k_0} t}}
-\I E_{\vec k_2, \vec k_2}^{-2\vec k_2} A_{\vec k_2}^* A_{-2\vec k_2}^*\E^{\I\Xi_{k_2, k_2}^{2 k_2}t}-\I E_{\vec k_2, \vec k_1}^{-\vec k_0} A_{\vec k_1}^* A_{-\vec k_0}^*\E^{\I\Xi_{k_2, k_1}^{k_0}t},\nonumber
\end{align}
\begin{align}
&\dot A_{\vec -k_1}^* \simeq \I M_{\vec k_2,-\vec k_0}^{-\vec k_1} A_{\vec k_2}^*A_{-\vec k_0}^*\E^{\I\Omega_{k_2,k_0}^{k_1} t}+\I M_{\vec k_1,-2\vec k_1}^{-\vec k_1} A_{\vec k_1}^*A_{-2\vec k_1}^*\E^{\I\Omega_{k_1,2k_1}^{k_1} t}
\redm{+\I M_{-\vec k_1, \vec k_0}^{\vec k_2} A_{\vec k_2}^*A_{\vec k_0}\E^{-\I\Omega_{k_1, k_0}^{k_2} t}}\label{A_k-1_conj_derivative}\\
&+\I M_{-\vec k_1, 2\vec k_1}^{\vec k_1} A_{\vec k_1}^*A_{2\vec k_1}\E^{-\I\Omega_{k_1, 2k_1}^{k_1} t}+\I M_{-\vec k_1, \vec k_2}^{\vec k_2-\vec k_1} A_{\vec k_2-\vec k_1}^*A_{\vec k_2}\E^{-\I\Omega_{k_1, k_2}^{|\vec k_2-\vec k_1|} t} +0
+\I E_{-\vec k_1, \vec k_2}^{-\vec k_2+\vec k_1} A_{\vec k_2} A_{-\vec k_2+\vec k_1} \E^{-\I\Xi_{k_1, k_2}^{|-\vec k_2+\vec k_1|}t}+0,\nonumber
\end{align}
\begin{align}
&\dot A_{\vec -k_2}^* \simeq \I M_{\vec k_1,-\vec k_0}^{-\vec k_2} A_{\vec k_1}^*A_{-\vec k_0}^*\E^{\I\Omega_{k_1,k_0}^{k_2} t}+\I M_{\vec k_2,-2\vec k_2}^{-\vec k_2} A_{\vec k_2}^*A_{-2\vec k_2}^*\E^{\I\Omega_{k_2,2k_2}^{k_2} t}
\redm{+\I M_{-\vec k_2, \vec k_0}^{\vec k_1} A_{\vec k_1}^*A_{\vec k_0}\E^{-\I\Omega_{k_2, k_0}^{k_1} t}}\label{A_k-2_conj_derivative}\\
&+\I M_{-\vec k_2, 2\vec k_2}^{\vec k_2} A_{\vec k_2}^*A_{2\vec k_2}\E^{-\I\Omega_{k_2, 2k_2}^{k_2} t}+\I M_{-\vec k_2, \vec k_1}^{\vec k_1-\vec k_2} A_{\vec k_1-\vec k_2}^*A_{\vec k_1}\E^{-\I\Omega_{k_2, k_1}^{|\vec k_1-\vec k_2|} t} +0
+\I E_{-\vec k_2, \vec k_1}^{-\vec k_1+\vec k_2} A_{\vec k_1} A_{-\vec k_1+\vec k_2} \E^{-\I\Xi_{k_2, k_1}^{|-\vec k_1+\vec k_2|}t}+0,\nonumber
\end{align}
\begin{align}
&\dot A_{\vec k_0 + \vec k_1} \simeq \redm{-\I M_{\vec k_1,\vec k_0}^{\vec k_0 + \vec k_1} A_{\vec k_1}A_{\vec k_0}\E^{-\I\Omega_{k_1, k_0}^{|\vec k_0 + \vec k_1|}t}}-\I M_{\vec k_2, 2\vec k_1}^{\vec k_0 + \vec k_1} A_{\vec k_2}A_{2\vec k_1}\E^{-\I\Omega_{k_2, 2k_1}^{|\vec k_0 + \vec k_1|} t}\label{A_k0+k1_derivative}\\
&-\I M_{\vec k_0 + \vec k_1, -\vec k_0}^{\vec k_1} A_{\vec k_1}A_{-\vec k_0}^*\E^{\I\Omega_{|\vec k_0 + \vec k_1|, k_0}^{k_1} t}-\I M_{\vec k_0 + \vec k_1, -2\vec k_1}^{\vec k_2} A_{\vec k_2}A_{-2\vec k_1}^*\E^{\I\Omega_{|\vec k_0 + \vec k_1|, 2 k_1}^{k_2} t} - \I M_{\vec k_0 + \vec k_1, \vec k_1}^{2\vec k_1+\vec k_0} A_{2\vec k_1+\vec k_0}A_{\vec k_1}^*\E^{\I\Omega_{|\vec k_0 + \vec k_1|, \vec k_1}^{|2\vec k_1+\vec k_0|} t}\nonumber\\
&- \I M_{\vec k_0 + \vec k_1, \vec k_2}^{2\vec k_0} A_{2\vec k_0}A_{\vec k_2}^*\E^{\I\Omega_{|\vec k_0 + \vec k_1|, \vec k_2}^{2k_0} t}
-\I E_{\vec k_0 + \vec k_1, \vec k_1}^{-\vec k_0 -2\vec k_1} A_{\vec k_1}^* A_{-\vec k_0 -2\vec k_1}^*\E^{\I\Xi_{|\vec k_0 + \vec k_1|, k_1}^{|\vec k_0 +2\vec k_1|}t}-\I E_{\vec k_0 + \vec k_1, \vec k_2}^{-2\vec k_0} A_{\vec k_2}^* A_{-2\vec k_0}^*\E^{\I\Xi_{|\vec k_0 + \vec k_1|, k_2}^{2 k_0}t},\nonumber
\end{align}
\begin{align}
&\dot A_{\vec k_0 + \vec k_2} \simeq \redm{-\I M_{\vec k_2,\vec k_0}^{\vec k_0 + \vec k_2} A_{\vec k_2}A_{\vec k_0}\E^{-\I\Omega_{k_2, k_0}^{|\vec k_0 + \vec k_2|}t}}-\I M_{\vec k_1, 2\vec k_2}^{\vec k_0 + \vec k_2} A_{\vec k_1}A_{2\vec k_2}\E^{-\I\Omega_{k_1, 2k_2}^{|\vec k_0 + \vec k_2|} t}\label{A_k0+k2_derivative}\\
&-\I M_{\vec k_0 + \vec k_2, -\vec k_0}^{\vec k_2} A_{\vec k_2}A_{-\vec k_0}^*\E^{\I\Omega_{|\vec k_0 + \vec k_2|, k_0}^{k_2} t}-\I M_{\vec k_0 + \vec k_2, -2\vec k_2}^{\vec k_1} A_{\vec k_1}A_{-2\vec k_2}^*\E^{\I\Omega_{|\vec k_0 + \vec k_2|, 2 k_2}^{k_1} t} - \I M_{\vec k_0 + \vec k_2, \vec k_2}^{2\vec k_2+\vec k_0} A_{2\vec k_2+\vec k_0}A_{\vec k_2}^*\E^{\I\Omega_{|\vec k_0 + \vec k_2|, \vec k_2}^{|2\vec k_2+\vec k_0|} t}\nonumber\\
&- \I M_{\vec k_0 + \vec k_2, \vec k_1}^{2\vec k_0} A_{2\vec k_0}A_{\vec k_1}^*\E^{\I\Omega_{|\vec k_0 + \vec k_2|, \vec k_1}^{2k_0} t}
-\I E_{\vec k_0 + \vec k_2, \vec k_2}^{-\vec k_0 -2\vec k_2} A_{\vec k_2}^* A_{-\vec k_0 -2\vec k_2}^*\E^{\I\Xi_{|\vec k_0 + \vec k_2|, k_2}^{|\vec k_0 +2\vec k_2|}t}-\I E_{\vec k_0 + \vec k_2, \vec k_1}^{-2\vec k_0} A_{\vec k_1}^* A_{-2\vec k_0}^*\E^{\I\Xi_{|\vec k_0 + \vec k_2|, k_1}^{2 k_0}t},\nonumber
\end{align}
\begin{align}
&\dot A_{-\vec k_0 - \vec k_1}^* \simeq \I M_{\vec k_1,-\vec k_0 - 2\vec k_1}^{-\vec k_0 - \vec k_1} A_{\vec k_1}^*A_{-\vec k_0 - 2\vec k_1}^*\E^{\I\Omega_{k_1,|\vec k_0 + 2\vec k_1|}^{|\vec k_0 + \vec k_1|}t}+\I M_{\vec k_2, -2\vec k_0}^{-\vec k_0 - \vec k_1} A_{\vec k_2}^*A_{-2\vec k_0}^*\E^{\I\Omega_{k_2, 2k_0}^{|\vec k_0 + \vec k_1|} t}\label{A_-k0-k1_conj_derivative}\\
&+\I M_{-\vec k_0 - \vec k_1, \vec k_0 + 2\vec k_1}^{\vec k_1} A_{\vec k_1}^*A_{\vec k_0 + 2\vec k_1}\E^{-\I\Omega_{|\vec k_0 + \vec k_1|, |\vec k_0 + 2\vec k_1|}^{k_1} t}+\I M_{-\vec k_0 - \vec k_1, 2\vec k_0}^{\vec k_2} A_{\vec k_2}^*A_{2\vec k_0}\E^{-\I\Omega_{|\vec k_0 + \vec k_1|, 2 k_0}^{k_2} t}\nonumber\\
&+ \I M_{-\vec k_0 - \vec k_1, \vec k_1}^{-\vec k_0} A_{-\vec k_0}^*A_{\vec k_1}\E^{-\I\Omega_{|\vec k_0 + \vec k_1|, \vec k_1}^{k_0} t}
+ \I M_{-\vec k_0 - \vec k_1, \vec k_2}^{-2\vec k_1} A_{-2\vec k_1}^*A_{\vec k_2}\E^{-\I\Omega_{|\vec k_0 + \vec k_1|, k_2}^{2k_1} t}\nonumber\\
&\redm{+\I E_{-\vec k_0 - \vec k_1, \vec k_1}^{\vec k_0} A_{\vec k_1} A_{\vec k_0}\E^{-\I\Xi_{|\vec k_0 + \vec k_1|, k_1}^{k_0}t}}+\I E_{-\vec k_0 - \vec k_1, \vec k_2}^{2\vec k_1} A_{\vec k_2} A_{2\vec k_1}\E^{-\I\Xi_{|\vec k_0 + \vec k_1|, k_2}^{2 k_1}t},\nonumber
\end{align}
\begin{align}
&\dot A_{-\vec k_0 - \vec k_2}^* \simeq \I M_{\vec k_2,-\vec k_0 - 2\vec k_2}^{-\vec k_0 - \vec k_2} A_{\vec k_2}^*A_{-\vec k_0 - 2\vec k_2}^*\E^{\I\Omega_{k_2,|\vec k_0 + 2\vec k_2|}^{|\vec k_0 + \vec k_2|}t}+\I M_{\vec k_1, -2\vec k_0}^{-\vec k_0 - \vec k_2} A_{\vec k_1}^*A_{-2\vec k_0}^*\E^{\I\Omega_{k_1, 2k_0}^{|\vec k_0 + \vec k_2|} t}\label{A_-k0-k2_conj_derivative}\\
&+\I M_{-\vec k_0 - \vec k_2, \vec k_0 + 2\vec k_2}^{\vec k_2} A_{\vec k_2}^*A_{\vec k_0 + 2\vec k_2}\E^{-\I\Omega_{|\vec k_0 + \vec k_2|, |\vec k_0 + 2\vec k_2|}^{k_2} t}+\I M_{-\vec k_0 - \vec k_2, 2\vec k_0}^{\vec k_1} A_{\vec k_1}^*A_{2\vec k_0}\E^{-\I\Omega_{|\vec k_0 + \vec k_2|, 2 k_0}^{k_1} t}\nonumber\\
&+ \I M_{-\vec k_0 - \vec k_2, \vec k_2}^{-\vec k_0} A_{-\vec k_0}^*A_{\vec k_2}\E^{-\I\Omega_{|\vec k_0 + \vec k_2|, \vec k_2}^{k_0} t}
+ \I M_{-\vec k_0 - \vec k_2, \vec k_1}^{-2\vec k_2} A_{-2\vec k_2}^*A_{\vec k_1}\E^{-\I\Omega_{|\vec k_0 + \vec k_2|, k_1}^{2k_2} t}\nonumber\\
&\redm{+\I E_{-\vec k_0 - \vec k_2, \vec k_2}^{\vec k_0} A_{\vec k_2} A_{\vec k_0}\E^{-\I\Xi_{|\vec k_0 + \vec k_2|, k_2}^{k_0}t}}+\I E_{-\vec k_0 - \vec k_2, \vec k_1}^{2\vec k_2} A_{\vec k_1} A_{2\vec k_2}\E^{-\I\Xi_{|\vec k_0 + \vec k_2|, k_1}^{2 k_2}t},\nonumber
\end{align}
Terms with $\dot A_{\vec k_1}^*$ and $\dot A_{\vec k_2}^*$ are easy to obtain from~\eqref{A_k1_derivative} and~\eqref{A_k2_derivative} respectively, but they do not produce $A_{\vec k_0}$-terms resonating with necessary complex exponents in~\eqref{A_k0_second_derivative_SM}, thus we omit them.
\end{document}